\documentclass[11pt,a4paper]{article}
\usepackage[utf8]{inputenc}
\usepackage[T1]{fontenc}
\usepackage{lmodern}
\usepackage[english]{babel}
\usepackage[margin=2.85cm]{geometry} 
\usepackage{booktabs} 
\usepackage{setspace} 
\usepackage[colorlinks=true, citecolor=blue, linkcolor=blue, urlcolor=blue]{hyperref} 

\usepackage{amsmath,amstext,amsgen,amsbsy,amsopn,amsfonts,amssymb}
\usepackage{easybmat}
\usepackage{graphics}
\usepackage[pdftex]{graphicx}
\usepackage{epsfig}
\usepackage{amsthm}
\usepackage{bm}
\usepackage{algorithm}
\usepackage{algorithmic}
\newtheorem{theorem}{Theorem}
\newtheorem{lemma}{Lemma}

\usepackage{wrapfig}
\usepackage{esvect}
\usepackage{multirow}
\usepackage{array}
\usepackage{hyperref}
\usepackage{fancyvrb}
\usepackage{caption} 
\usepackage{xcolor}

\let\oldfootnote\footnote
\renewcommand{\footnote}{\fontsize{9}{11}\selectfont\oldfootnote}

\title{Fuzzy Join of Data with Shared Features}
\author{
Donghui Yan$^{\dag *}$, Yingjie Wang$^{\dag *}$, Haiping Xu$^{\ddag *}$, Chenyu Li$^{\$}$, Hongyu Zhao$^{\P}$
\\[0.12in]
$^\dag$Mathematics and Data Science\\[0.03in]
$^\ddag$Computer and Information Science\\[0.05in]
$^{*}$University of Massachusetts, Dartmouth, MA\\[0.09in]
$^{\$}$Data Science, Columbia University\\[0.08in]
$^\P$School of Public Health, Yale University
}

\begin{document}

\maketitle

\begin{abstract}
With the emergence of big data and distributed computing, it is increasingly often that the dataset of interest has features 
shared by some auxiliary data. Inspired by the join operation in relational database, we propose an efficient algorithm---{\it fuzzy join}---that 
could leverage the auxiliary data via the shared features for enhanced learning in the context of classification. Fuzzy join 
achieves this by extracting information along features in the auxiliary but not the original data. It extends the scope of dataset 
joins to non-index key columns and also allows non-exact match between rows from different datasets. Experiments on 
synthesized and benchmark data with varying levels of `difficulty' demonstrate that fuzzy join is feasible and can potentially 
help improve classification performance. We also derive theoretical insights behind the empirical success of fuzzy join.  
\end{abstract}




\section{Introduction}
\label{section:introduction}
With the emergence of big data and distributed computing, it is increasingly often that information available from 
external data sources can substantially complement the data under study. How to effectively leverage such information 
has become a promising area of research given their ubiquitous presence in the real world. Our interest is to enhance 
learning and inference using such information, in particular prediction and classification.
\\
\\
In order to take advantage of such information, the external data need to be related, in some way, 
to the data of interest. We consider a setting where the external data and the data under study share some
features. This would represent a broad class of data seen in practice. One can easily imagine that
there are multiple organizations with each providing one type of services to its customers. Naturally each organization 
needs to maintain information about its customers. In terms of data, those columns related to customer profiles 
might become shared features among organization-specific datasets. In the following, we will use two examples 
to illustrate the potential applications of such a problem setting. 
\\
\\
{\textbf{Example 1.}} A loan vendor wishes to estimate the default probability (i.e., the probability that a customer 
would fail to pay the loan on time) for its customers. The loan vendor currently has data, say $D_1$. To potentially improve 
the `accuracy' of the estimation, the vendor purchased data $D_2$ from a bank, and data $D_3$ from a credit 
card company. For privacy concerns, data $D_2$ and $D_3$ both have all the sensitive information such as 
the customer IDs removed from the data (but other columns of customer profile remain in the data). Assume that 
record linkage is not feasible among the data. How could the vendor make the best use of data $D_2$ and $D_3$? 
Due to the difference in business focus, the variables used by data $D_1$, $D_2$, and $D_3$ would be different, 
but we expect that they all contain some columns (features) about the customer profile, that is, shared features. 
\\
\\
\textbf{Example 2.} In medical practice, patients may visit different hospitals or health organizations for the sake 
of convenience (e.g., close to home or working places) or for treatments associated with different specialties. As 
a result, different medical organizations may own data about different aspects of patients, in addition to some common 
information about the patients. Now suppose the identity of patients are removed for privacy concerns. How could 
individual organizations improve their treatment of the patients given access to anonymized data from other 
organizations?
\begin{figure}[htb]
\centering
\begin{center}
\hspace{0cm}
\includegraphics[scale=0.43,clip]{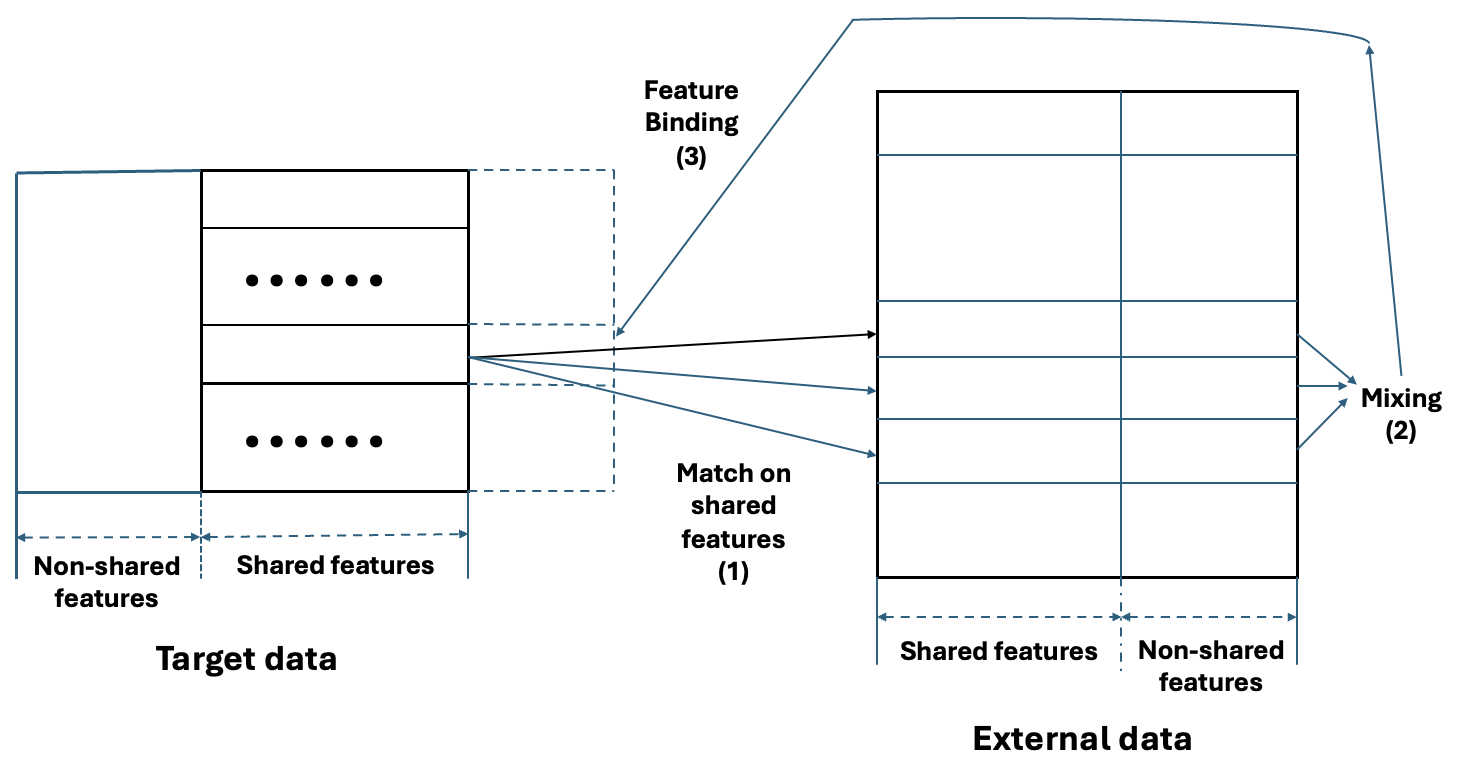}
\end{center}
\abovecaptionskip=-2pt
\caption{\it Illustration of data with shared features and fuzzy join. The target data is the dataset under study, and the auxiliary data 
is the dataset used to extend the target dataset by appending to it some of its features. }  
\label{figure:dataOverlap}
\end{figure}
\\
\\
As an illustration, Figure~\ref{figure:dataOverlap} shows the dataset under study (i.e., target data) and the dataset 
(i.e., auxiliary or external data) that has information complemental to the target data. The complementary information 
is represented in the form of additional columns of features (beyond the shared features). 
How to effectively leverage the complemental information? Our strategy is to carry out a {\it join} operation in relational 
databases \cite{Ullman1982} 
to expand the target dataset by appending those non-shared columns of complementary features from 
the auxiliary data. Now that the target dataset is enriched with additional columns (features), better prediction 
or classification can be expected. 
\\
\\
Related work is mostly in the area of data fusion or data integration \cite{ZhangOuyangZhao2017, Gagolewski2022}. 
A major body of existing work uses one dataset for learning while leveraging auxiliary datasets as regularizers \cite{BalestrieroBottou2022}, 
side information \cite{XingNgJordanRussell2002}, or each individual piece of auxiliary data contributes to one part of a loss function which are 
then aggregated by a linear combination. Another line of related work is transfer learning \cite{Caruana1997} where the 
auxiliary dataset either serves to learn an initial model which is then used as starting point for later stage of learning on 
the target dataset \cite{TanSunKong2018, DevlinLee2019, ShafahiStuder2020,AgarwalSondhi2021}, or to be selectively 
added to the original dataset for an enlarged training sample \cite{DaiYang2007,YanTMA2023}. Yet another class of 
related work is in semi-supervised learning where the auxiliary data are used in the unsupervised part to encode such 
information as clusters or subgroups etc. While highly successful in practice, none of these approaches are applicable 
to the setting we are interested in; one would not expect a customer behavior model trained on a standard bank dataset 
to generalize well to a credit card dataset. Also related is work on privacy attacks \cite{EdgeCoop2020}. The problem 
setting we are working on is different. The auxiliary datasets are not required to have the same set of variables as the 
target data. We try to take advantage of the fact that different datasets have shared variables (columns) and are about 
a similar population of entities.
\\
\\
The remainder of this paper is structured as follows. In Section \ref{section:method}, we describe in detail 
our proposed approach. This is followed by experiments on both synthesized and benchmark datasets in 
Section~\ref{section:experiments}. In Section~\ref{section:theory}, we present some theoretical analysis on our approach. 
Finally, we conclude in Section~\ref{section:conclusions}.  
\section{Proposed approach}
\label{section:method}
Our approach is inspired by the {\it join} operation in relational databases \cite{Ullman1982}. In a relational database 
management system (DBMS), there are multiple tables (i.e., datasets) with each about a different aspect of some entities; 
some tables in the system may share a few columns. For example, in DBMS at some organization, one table may contain 
details of the job functionality of its employees, and another table has information about the payroll of its employees. To 
generate a complete profile of all its current employees, one needs to combine different aspects of employees 
from these two tables. Note that these two tables do not need to have exactly the same set of employees, e.g., one may 
contain only current employees while the other also retired employees. The {\it key} to link the two datasets could be the 
employee ID. More generally, one can generate a third table using a key that consists of several shared columns in the 
two tables, e.g., all female employees with more than 5 years of services. Such an operation is called {\it join}. Note the 
linking (or join) of different tables in relational DBMS is the exact match of rows (or records) on shared columns. 
\\
\\
We will extend the idea of {\it join} to non-exact match on some shared columns since exact match on key columns would 
require a specified key, which is sometimes not feasible in practice due to privacy concerns where information such as employee 
IDs are not shared, and also we wish to be more general in the sense that we just need to find a `match' with `similar' values 
on the shared columns from another dataset (i.e., the {\it auxiliary data}). Our proposed extension is termed as {\it fuzzy join}. 
\\
\\
Once a fuzzy join is performed, all or part of the non-shared columns (features) from the auxiliary dataset will be
appended (i.e., bound) to the dataset of interest after a `mixing' of matched rows. So, with fuzzy join, the target dataset will gain a few 
additional columns. As more information is included, improved learning (i.e., classification) is expected. An illustration 
of fuzzy join is given in Figure~\ref{figure:dataOverlap}. Note that, in practice, multiple auxiliary datasets may exist, 
and in this work we only consider one for simplicity. Next we describe its algorithmic implementation. 
\subsection{Fuzzy Join}
\label{section:alg_FuzzyJoin}
There are two main steps in implementing fuzzy join. The first step is to find `best' matches for each record 
in the target dataset. Instead of finding a single `best' match, we look for a number of top matches. This is to take into 
account of the possibility that there might be multiple instances that are equally good matches under a given metric, 
and also the possibility that noises in the data might change the relative order of distances between data points. 
\\
\\
We implement the match process by k-nearest neighbor (kNN) search on the shared columns, and the k nearest neighbors 
are treated as the top matches which are used to calculate, by columnwise averaging, complementary columns 
to be appended to the original data. Let $\tilde{f}_1, ..., \tilde{f}_q$ be the set of complementary features present in the 
auxiliary but not in the original data. Consider an instance $x$ in the original data. Let its $K$ top matches from the 
auxiliary data be $x_1,...,x_K$. Let $x(f)$ denote the value of point $x$ on feature $f$. Then the value of $x$ on 
complementary feature $\tilde{f}_i, i=1,...,q$ is given by 
\begin{equation*}
x({\tilde{f}_i }) = \frac{1}{K} \sum_{j=1}^K x_j \left( \tilde{f}_i \right ).
\end{equation*}
\\
To give an algorithmic description of fuzzy join, let us 
assume $D_1$ and $D_2$ are the target and auxiliary datasets, respectively. 
Let their feature sets be denoted by $\mathcal{F}_1$ and $\mathcal{F}_2$, respectively. 
Let $\mathcal{F}_s=\mathcal{F}_1 \cap \mathcal{F}_2$ 
denote the set of features shared by $D_1$ and $D_2$.
Let $K$ be the number of top matches we consider. The fuzzy join algorithm is then described by Algorithm~\ref{algorithm:fuzzyJoin} 
as follows.
\begin{algorithm}[h]
\caption{\it~fuzzyJoin($D_1, D_2$, $\mathcal{F}_s$, K)}
\label{algorithm:fuzzyJoin}
\begin{algorithmic}[1]
\FOR {each instance $x \in D_1$}
	\STATE Find its K-nearest neighbors in $D_2$ along features $\mathcal{F}_s$; 
	\STATE Let $x_j, j=1, 2, ..., K$ be the K-nearest neighbors of $x$;
	\FOR {each feature $f \in \mathcal{F}_2 \setminus \mathcal{F}_s$}
		\STATE Calculate the mean of $\{x_j:~j=1,...,K\}$ along feature $f$;
		\STATE Let $x(f)$ denote the mean of K-nearest neighbors of $x$ on feature $f$;
	\ENDFOR
	\STATE Append $\left(x(f)\right)_{f \in \mathcal{F}_2 \setminus \mathcal{F}_s}$ to $x$ as additional features;
\ENDFOR
\STATE return column-extended $D_1$;
\end{algorithmic}
\end{algorithm} 
\subsection{kNN search by Random projection forests}
\label{section:impRPF}
A direct implementation of kNN search in fuzzy join would cost $O(mn)$ where $m$ and $n$ are the number of data points 
in the target and auxiliary data, respectively. For computational efficiency, we will use random projection forests (rpForests) 
\cite{rpForestsArXiv2018} for fast kNN search. rpForests is known to rival the previously dominating method, locality sensitive 
hashing (LSH) \cite{LSH1998, AndoniIndyk2008}, for kNN search on a number of metrics such as recall rate, memory footprint, 
and robustness to varying data distributions etc while being much easier to implement, tune and run. Additionally, {\it rpForsts} 
has the desirable property that the search will follow the geometry (or the low-dimensional manifolds), instead of coordinates, 
of the data, thus can effectively handle complex and high dimensional data.
\\
\\
Our description of the {\it rpForests} algorithm is based on \cite{rpForestsArXiv2018}.
{\it rpForests} is an ensemble of random projection trees (rpTrees) \cite{RPTree} with the possibility of projections selection 
during tree growth \cite{rpForestsArXiv2018}. 
{\it rpForests} combines the power of ensemble methods \cite{Bagging,RF,Adaboost,netflix2012} and the flexibility of trees.
It can be computed very efficiently with a log-linear (i.e., $O(n\log(n))$) 
average computational complexity for growth and $O(\log(n))$ for search where $n$ is the number of data points. 
The computation can speed up by taking advantage of the multi-core or parallel computing machinery \cite{rpForestsArXiv2018,dc22019}. 
The locality-preserving property of {\it rpForests} allows it to find k-nearest neighbors very effectively.
\\
\\
Each tree in {\it rpForests} is an rpTree. The growth of an rpTree follows a recursive procedure. It starts by treating 
the entire data as the root node and then split it into two child nodes according to a randomized splitting rule. On 
each child node, the same splitting procedure applies recursively until some stopping criterion is met, e.g., the 
node becomes too small (i.e., contains too few data points). When splitting a tree node $W$, a direction 
$\stackrel{\rightharpoonup}{r}$ is randomly chosen, and then all the data points in $W$ are projected along 
$\stackrel{\rightharpoonup}{r}$. A popular choice is to split $W$ by the median of the projections 
$W_{\stackrel{\rightharpoonup}{r}}$ (i.e., the set of projection of each point in set $W$ along direction 
$\stackrel{\rightharpoonup}{r}$). 
\\
\\
Once {\it rpForests} is built, we can perform kNN efficiently. Given a query point $x$, we first let $x$
traverse through each tree in {\it rpForests} until it reaches a leaf node. Then we collect all the data points in such leaf nodes, 
and report the k points nearest to $x$ among this collection as the k-nearest neighbors of $x$. For a more detailed
description of kNN search by {\it rpForests}, please refer to \cite{rpForestsArXiv2018}.
\section{Experiments}
\label{section:experiments}
We carry out experiments on both synthesized and benchmark data. Synthesized data are generated
from Gaussian mixtures. The benchmark datasets are taken from the UC Irvine Machine Learning Repository \cite{UCI}.
In all our experiments, Random Forests (RF) \cite{RF} is used as the classifier; we fix the number of trees to be 100 
and the number of variables to try at each node split to be $\sqrt{p}$ (the default value suggested by RF). 
The experimental results are presented in Section~\ref{section:expGMixture} and Section~\ref{section:expUCI}, 
respectively.
\subsection{Gaussian mixtures}
\label{section:expGMixture}
\begin{figure}[htb]
\centering
\begin{center}
\hspace{0cm}
\includegraphics[scale=0.52,clip,angle=-90]{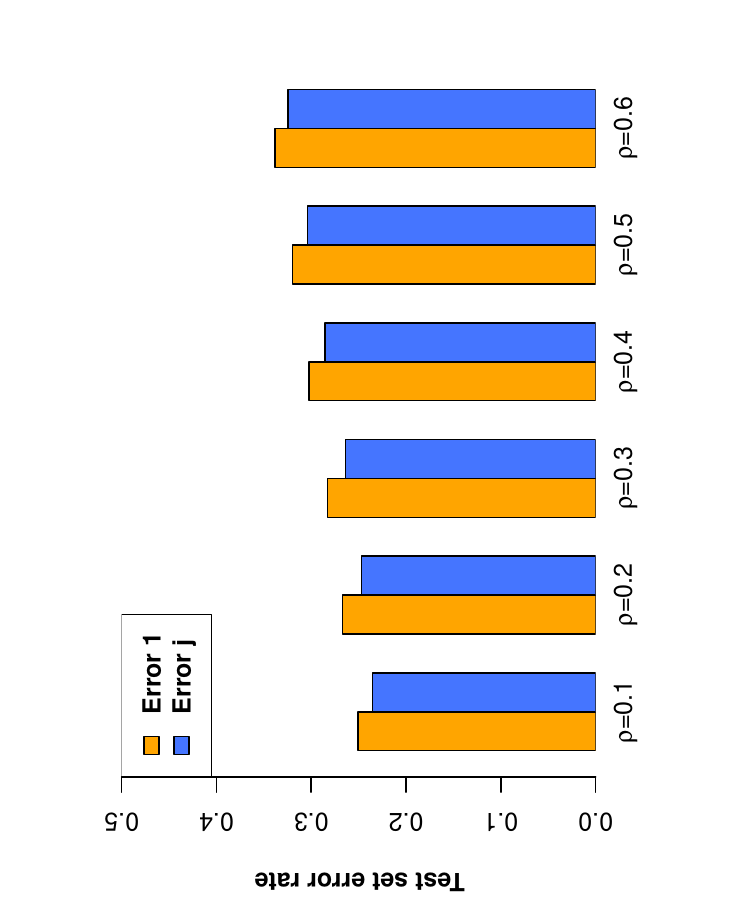}

\end{center}
\abovecaptionskip=-32pt
\caption{\it Test set error rates on Gaussian mixture $\mathcal{G}_2$. Error\textsubscript{1} 
and Error\textsubscript{j} are the test set error rates when using dataset 1 alone and when using dataset 1 
with features fuzzy-joined from dataset 2, respectively.  }  
\label{figure:errG2}
\end{figure}

\begin{figure}[H]
\centering
\begin{center}
\hspace{0cm}
\includegraphics[scale=0.6,clip,angle=-90]{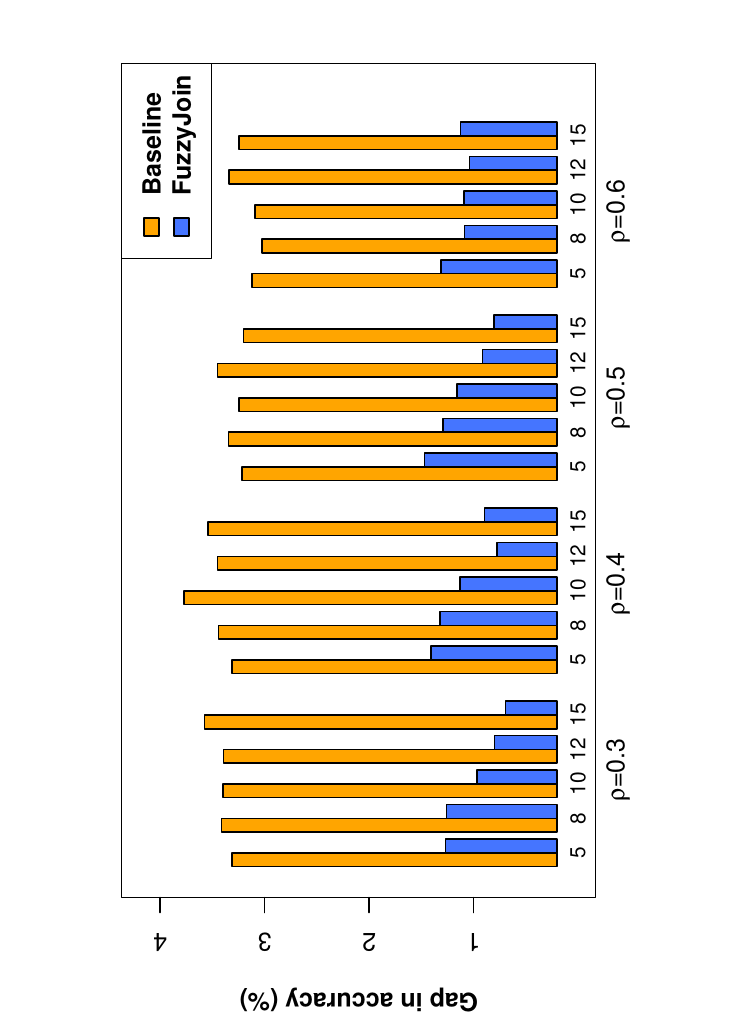}
\end{center}
\abovecaptionskip=-32pt
\caption{\it Gaps in accuracy by data generated by Gaussian mixture $\mathcal{G}_1$ with fuzzy join when compared 
to the case where instances from dataset 1 and 2 are perfectly aligned. Here `Baseline' means that dataset 1 is used 
without fuzzy join. Shown under the bars are the number of shared features.}  
\label{figure:shortJoinsPyr}
\end{figure}

\begin{figure}[H]
\centering
\begin{center}
\hspace{0cm}
\includegraphics[scale=0.5,clip,angle=-90]{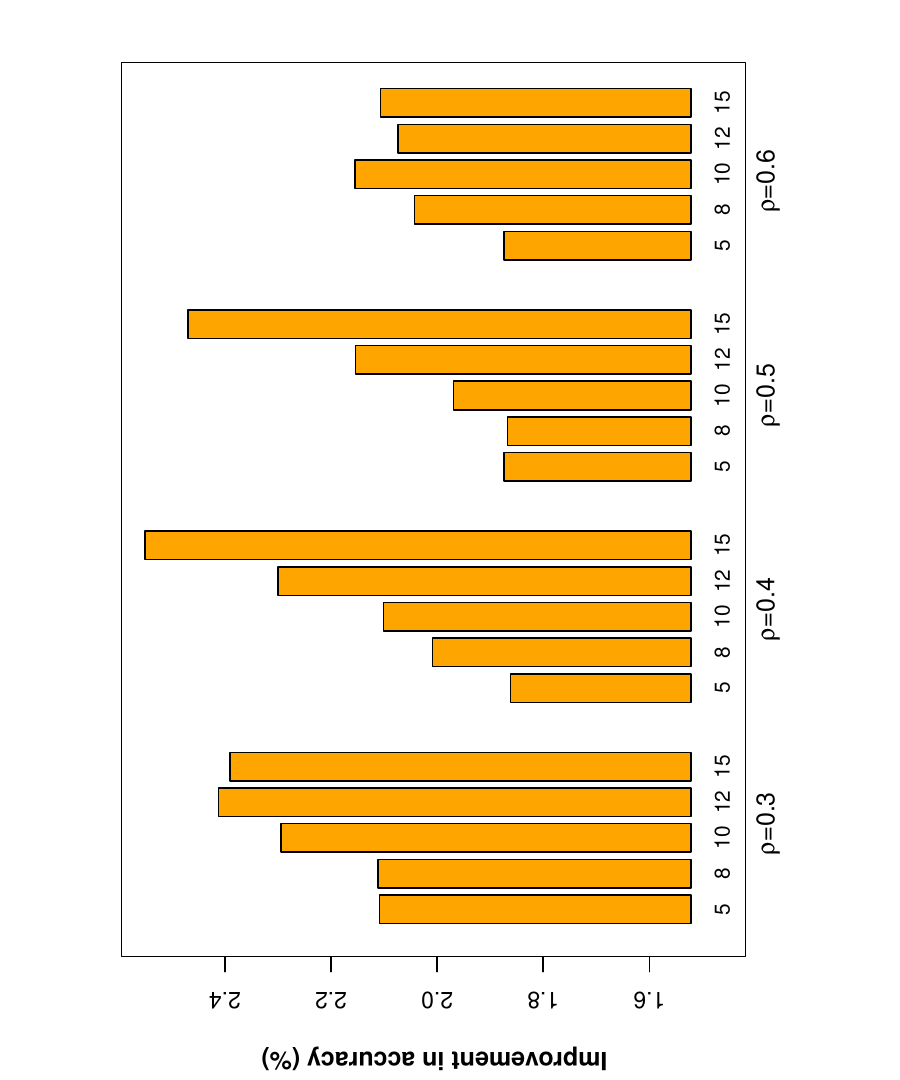}
\end{center}
\abovecaptionskip=-32pt
\caption{\it Improvements in accuracy by fuzzy join on data generated by Gaussian mixture $\mathcal{G}_2$ 
when compared to the original target data. The numbers under the bars are the number of shared features.}  
\label{figure:longJoinsPyr}
\end{figure}

The Gaussian mixture is used to generate synthesized data in our experiments. We consider two different scenarios, 
and term the associated Gaussian mixtures as $\mathcal{G}_1$ and $\mathcal{G}_2$, respectively. $\mathcal{G}_1$ 
corresponds to a simple case where for each record in dataset 1, there is a corresponding record in dataset 2 but the records 
are not aligned or linked when applying the joining algorithm (i.e., we do not use the knowledge on which record 
in dataset 1 corresponds to which record in dataset 2). The purpose is to see how much the join algorithm improves 
upon the test set performance over that using individual datasets, and how well fuzzy join approaches the 
performance when the instances from the two datasets are perfectly aligned (equivalent to the case where 
one combined dataset is used with all 30 features present in the data). We term this as {\it short join}. 
\\
\\
$\mathcal{G}_2$ 
corresponds to a more general case where for each record in dataset 1, there is not necessary a record perfectly 
aligned in dataset 2. In both cases, we use the average value of matched records for complementary columns in 
dataset 2 to expand columns in dataset 1. We term this {\it long join} as potentially there might be many matched 
records in dataset 2. For both cases, we know which features are the shared features (which are simply the last few features 
in dataset 1 for simplicity of implementation). 
\\
\\
Gaussian mixture $\mathcal{G}_1$ is specified as 
\begin{eqnarray}
\label{eq:gm} \frac{1}{2}\mathcal{N}(\bm{\mu},\Sigma) + \frac{1}{2}
\mathcal{N}(\bm{-\mu},\Sigma),
\end{eqnarray}
where `1/2's indicate that half of the data are generated from $\mathcal{N}(\bm{\mu},\Sigma)$ and half
from $\mathcal{N}(\bm{-\mu},\Sigma)$. Here $\mathcal{N}(\bm{\mu},\Sigma)$
stands for a Gaussian distribution with mean $\bm{\mu} \in \mathbb{R}^p$ and covariance matrix $\Sigma$. 
We take $p=30$, and $\bm{\mu}=(0.3,...,0.3)^T$. The covariance matrix $\Sigma$ is defined such that its 
$(i,j)$-entry is given by 
\begin{equation*}
\Sigma_{ij}=\rho^{|i-j|}, ~\mbox{for $\rho \in \{0.1, 0.2, ..., 0.6\}$.}
\end{equation*}
If the data is from $\mathcal{N}(\bm{\mu},\Sigma)$, then we assign it a class label `1' otherwise a label `2'. 
The purpose of varying $\rho$ across different values is to generate data with a range of difficulty levels (for classification 
tasks). Similar approach was adopted by a number of work in the literature \cite{BickelLevina2008a, BickelLevina2008b, TACOMA}.
Dataset 1 uses the first 20 features while dataset 2 uses the last 20 features (the number of shared 
features is 10). The sample size for all datasets generated under $\mathcal{G}_1$ is 1000. We randomly 
sample half of dataset 1 for training and the rest for test, and this is repeated for 100 runs and the test set 
error rates are averaged.
\begin{figure}[htb]
\centering
\begin{center}
\hspace{0cm}
\includegraphics[scale=0.68,clip,angle=-90]{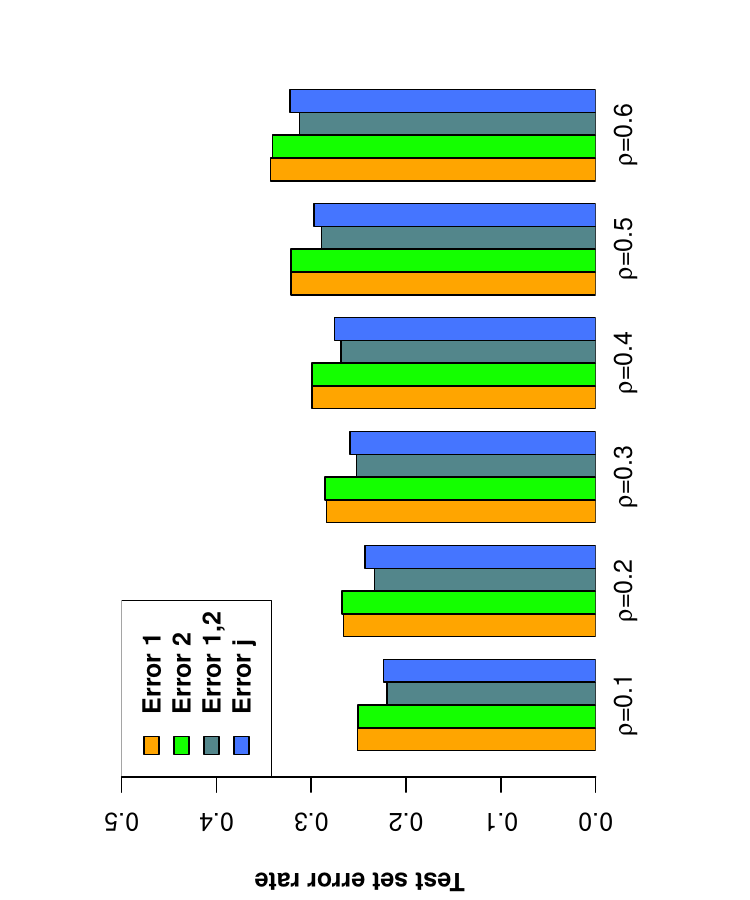}
\end{center}
\abovecaptionskip=-32pt
\caption{\it Test set error rates on Gaussian mixture $\mathcal{G}_1$. Error\textsubscript{1}, Error\textsubscript{2}, 
Error\textsubscript{1,2}, and Error\textsubscript{j} are the test set error rates when using dataset 1 alone, dataset 2 alone, 
datasets 1 and 2 perfectly aligned (equivalent to using one dataset with all 30 features), and dataset 1 with 
features fuzzy-joined from dataset 2, respectively. }  
\label{figure:errG1}
\end{figure}
\\
\\
The fuzzy join algorithm uses {\it rpForests} as implemented in \cite{rpForestsArXiv2018} for fast kNN search. 
The ensemble size for {\it rpForests} is set to be 10; no attempt is made to obtain the best results. The maximum 
size of a leaf node is fixed at $5$, as is the number of top matches, K, in fuzzy join. 
The experimental results are shown as Figure~\ref{figure:errG1}. It can be seen that, in all cases, fuzzy join leads 
to noticeable reductions on test set error rates. Note that all the experiments reported here serve the purpose of 
demonstrating the possibility of performance gain but not necessarily the `best' scenarios for fuzzy join. Figure~\ref{figure:errG1} 
also shows that the error rates achieved by fuzzy join are close to the case where the instances from the two datasets 
are perfectly aligned and used together in the learning algorithm (i.e., equivalent to using a combined dataset with all the 
30 features). This is to give a crude idea on what can possibly be achieved with fuzzy join. For a wide range 
of values of $\rho$, there are noticeable improvements due to fuzzy join over using a single dataset. 
\\
\\
Gaussian mixture $\mathcal{G}_2$ is generated similarly as $\mathcal{G}_1$, but we no longer assume each instance
in dataset 1 can be perfectly matched with an instance in dataset 2, rather a fuzzy join has to be deployed. In order to
reasonably simulate datasets in the real world, for example in e-commerce, dataset 1 and, particularly dataset 2, are 
set to be larger than that for $\mathcal{G}_1$. We generate 15000 instances from $\mathcal{G}_2$ first. Then we randomly
sample 2000 instances to use as dataset 1 (which will be further evenly split as training and test set). Out of the remaining 
13000 instances, we randomly sample 10000 instances to use as dataset 2. Same as in $\mathcal{G}_1$, dataset 1 uses
the first 20 features while dataset 2 uses the last 20 features (so the number of shared features is 10). The number of 
rpTrees in rpForests in set to be 40 (a larger ensemble is required to ensure quality in kNN search with rpForests as the datasets 
are larger than those for $\mathcal{G}_1$), and we limit the tree leaf node size to be 5. 
\\
\\
The results are shown in Figure~\ref{figure:errG2}. 
It can be seen that, in all cases, fuzzy join leads to reduced test set error rates. 
The improvements over using dataset 1 alone is less than that for $\mathcal{G}_1$. This is likely because, for many
instances in dataset 1, the results from the join operation do not contain the aligned instance rather
an average of less optimal matches. 
\\
\noindent
We also conduct experiments to evaluate the effect of the number of shared features for both 
data generated by $\mathcal{G}_1$ and $\mathcal{G}_2$. The results are shown as Figure~\ref{figure:shortJoinsPyr}
and Figure~\ref{figure:longJoinsPyr}, respectively. Reductions on test set error rates
can be observed, and the performance gap between fuzzy join and the case of perfect alignment 
of two datasets is small. Generally more shared features tend to further reduce error rates. This is because having more 
shared features would lead to better matches of rows in the two datasets, provided that the number of shared features 
has not saturated. Here `saturated' means further appending features in the data will not noticeably improve classification 
performance.  
\subsection{Benchmark data}
\label{section:expUCI}
\begin{figure}[H]
\centering
\begin{center}
\hspace{0cm}
\includegraphics[scale=0.54,angle=-90, clip]{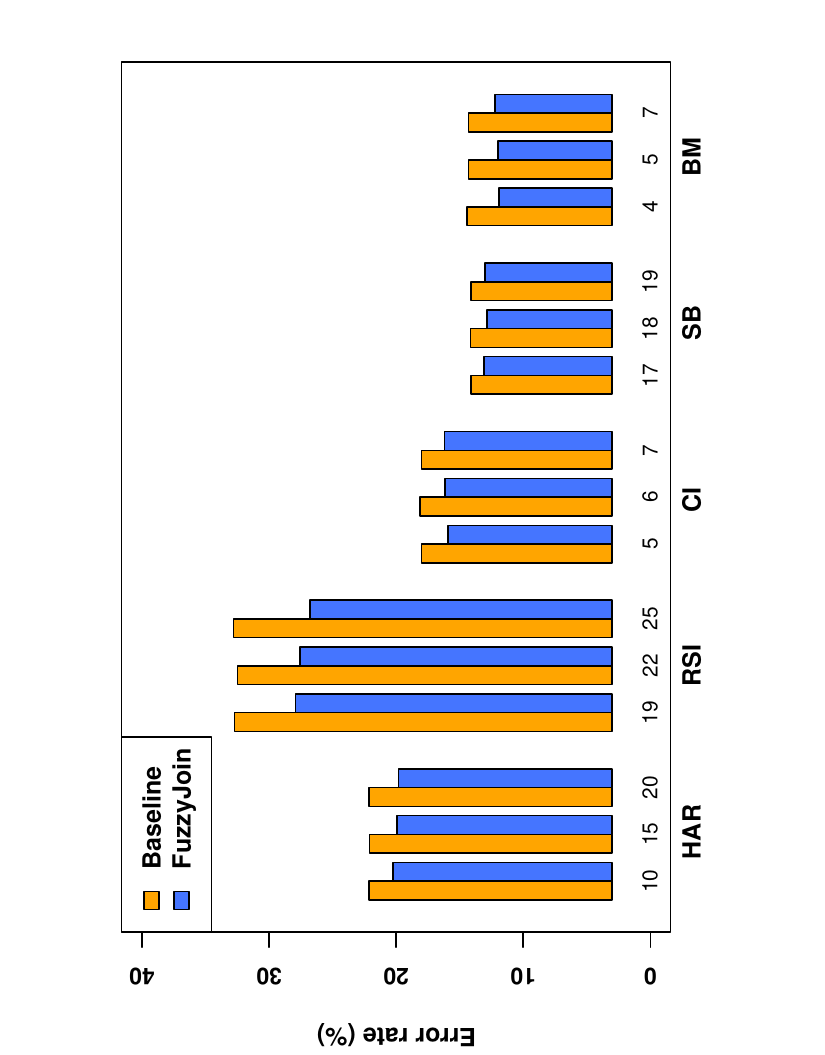}
\end{center}
\abovecaptionskip=-25pt
\caption{\it Test set error rates on benchmark data (long joins). Here `Baseline' indicates test set error rates when using dataset 1 alone.  }  
\label{figure:longJoinsBar}
\end{figure}

Five benchmark datasets are used in our experiments. Four of them, namely, Human activity recognition using smartphones (HAR), 
Census income (CI), Spambase (SB) and Bank Marketing (BM), are from the UC Irvine Machine learning Repository \cite{UCI} and 
the remote sensing (RSI) dataset is taken from \cite{rsDiagnosis2019}. A summary of the datasets is shown in Table~\ref{table:datasets}.
\begin{table}[htb]
\begin{center}
\setlength{\extrarowheight}{2pt}
\begin{tabular}{r|rrr}
\hline
Dataset                 			& Features     	&  \#Instances  &\#classes\\
\hline
HAR							& 40		& 10299    &6\\
Remote Sensing   				& 56 		& 2880      &7\\
Census Income          			& 14          & 48842  &2\\
Spambase                                         &  30         & 4600     &2\\
Bank Marketing 				&16		&45211	&2\\
\hline
\end{tabular}
\end{center}
\caption{A summary of benchmark datasets used in experiments.} 
\label{table:datasets}
\end{table}
\\
The experiments for the benchmark datasets are carried out similarly as that for the Gaussian mixture data in 
Section~\ref{section:expGMixture} with each of the benchmark datasets assuming the role of the data initially 
generated under Gaussian mixture $\mathcal{G}_2$ (that is, the data with 15000 instances). The number of 
shared features is indicated for individual datasets in 
Figure~\ref{figure:longJoinsBar}. If 
we index the features as those given in the data, the shared features are the ones in the middle. 
For each benchmark dataset, dataset 1 is a 40\% random sample with the rest for dataset 2; dataset 1 will be 
further evenly split into training and test sets. 
\\
\\
The test set error rates before and after feature-augmentation by fuzzy join
are shown in Figure~\ref{figure:longJoinsBar}. It can be seen that fuzzy join improves classification 
for all the benchmark datasets across varying numbers of shared features. The improvements are less substantial 
than that for the Gaussian mixtures experiments. Several possible factors might contribute. The set of shared features used 
in the experiment may not be informative enough (the benchmark datasets are used to demonstrate the feasibility of fuzzy join on real data but not necessary
the ones representing the `best' scenarios), or more error or noises are introduced during fuzzy join. 
\noindent
In Section~\ref{section:theory},
we will carry out a crude analysis which hopefully will shed lights on understanding when fuzzy join would be beneficial.
\section{Theoretical analysis}
\label{section:theory}
We will use the concept of {\it marginal benefit} to study if the additional features brought in by fuzzy 
join will be beneficial. {\it Marginal benefit} was originally proposed for diagnostic analysis \cite{rsDiagnosis2019} 
in remote sensing feature engineering. It was used to assess the value of some additional features (i.e., 
textual features) in improving a classifier with an original set of features, i.e., spectral features (quantities such
as the vegetation index under different thematic mapper bands), in land 
classification problems. The tool we use to assess the marginal benefit is the distance of separation calculated
for the set of features of interest. For a set of new features to be marginally beneficial, we require an increased 
distance of separation when they are appended to the original set of features. 
\\
\\
The {\it distance of separation} was studied by \cite{TACOMA} as an indication of the strength 
of a set of features. 
The associated theoretical model is the Gaussian mixture, due to it versatility 
in modeling the real data \cite{MclachlanPeel2000}. For simplicity, we consider the 2-component 
Gaussian mixture specified as
\begin{eqnarray}
\label{eq:gm} \Theta\mathcal{N}(\bm{\mu},\bm{\Sigma}) +(1-\Theta)
\mathcal{N}(-\bm{\mu},\bm{\Sigma}),
\end{eqnarray}
where $\Theta \in \{0,1\}$ indicates the label of an observation such
that $\mathbb{P}(\Theta=1)=\theta$, and $\mathcal{N}(\bm{\mu},\bm{\Sigma})$
stands for Gaussian distribution with mean $\bm{\mu} \in
\mathbb{R}^p$ and covariance matrix $\bm{\Sigma}$. Here W.L.O.G., we assume 
the center of the mixture components are $\pm \bm{\mu}$. This can be achieved
by shifting or rotating the data without changing the nature of the problem. For simplicity, 
we consider $\theta=\frac{1}{2}$ and the 0-1 loss.
\\
\\
The {\it distance of separation} is defined as
\begin{equation}
d_{\bm{\mathcal{F}}}=\bm{\mu}_{\bm{\mathcal{F}}}^T\bm{\Sigma}^{-1}\bm{\mu}_{\bm{\mathcal{F}}},
\label{eq:distSep}
\end{equation}
where $\bm{\mathcal{F}}$ indicates a set of features, $\bm{\Sigma}$ and $\pm \bm{\mu}$ are as
defined in \eqref{eq:gm}.
At an intuitive level, one can view $d_{\bm{\mathcal{F}}}$ as indicating how far apart 
the data is between different classes---the larger this distance is, the data are further
apart thus easier for a classification algorithm to locate the class boundary. It is related 
to the Bayes error of classification for which there is a well-known result.
\begin{lemma}[\cite{Anderson1958,DudaHart1973}]
\label{lemma:lemmaAnderson} For Gaussian mixture \eqref{eq:gm} and
0-1 loss, the Bayes error rate is given by
$\Phi(-\frac{1}{2}(\bm{\mu}_{\bm{\mathcal{F}}}^T\bm{\Sigma}^{-1}\bm{\mu}_{\bm{\mathcal{F}}})^{1/2})$
where $\Phi(\cdot)$ is defined as $=\int_{-\infty}^{x}
\frac{1}{\sqrt{2\pi}}e^{-\frac{z^2}{2}}dz$.
\end{lemma}
\vspace{6pt}
\noindent
In the fuzzy join algorithm, ideally the appending of additional features would lead to an increased distance of 
separation. However, fuzzy join also likely introduces two types of errors. One is the potential negative effects 
in bringing in ``irrelevant" features. To simplify our analysis, we assume this is small (as one can judge from the 
semantics of a feature to decide if it is to be included in the join operation). Other sources of errors are those 
due to the crudeness in matching instances and also in the averaging operation used in fuzzy join. We will show 
that fuzzy join helps when the benefits of joining additional features outweigh the effects from errors introduced 
by fuzzy join.    
\\
\\ 
Let the covariance matrix $\bm{\Sigma}$ be written as
\[\bm{\Sigma} = \left[
\begin{array}{cc}
\bm{A}_{11}              & \bm{A}_{12}\\
\bm{A}_{12}^T             & \bm{A}_{22} + \bm{B}_{22}\\
\end{array}
\right]\] 
where we assume the top-left block (i.e., $\bm{A}_{11}$) and bottom-right block (i.e., $\bm{A}_{22} + \bm{B}_{22})$ 
correspond to two sets of features $\bm{\mathcal{F}}_1$ and $\bm{\mathcal{F}}_2$ (namely, the set of original 
features and the set of additional features appended by fuzzy join), respectively, after a permutation of rows and 
columns of $\bm{\Sigma}$. Correspondingly, write $\bm{u}_{\bm{\mathcal{F}}}=[\bm{u}_1, \bm{u}_2]^T$ and $\bm{\mathcal{F}}=[\bm{\mathcal{F}}_1, \bm{\mathcal{F}}_2]^T$. We assume $||\bm{A}_{12}||_{F}=o(1)$ for a `low' dependence between 
two sets of features $\bm{\mathcal{F}}_1$ and $\bm{\mathcal{F}}_2$; here $||.||_{F}$ denotes 
the Frobenius norm \cite{GolubVanLoan1989} and $o(1)$ is the little-o notation indicating that the quantity is small 
compared to 1. 
\\
\\
For simplicity, we assume error in cross-covariance between $\bm{\mathcal{F}}_1$ and 
$\bm{\mathcal{F}}_2$ features due to fuzzy join 
is negligible. The bottom-right block is the covariance matrix of features in $\bm{\mathcal{F}}_2$; it is written as $\bm{A}_{22} + \bm{B}_{22}$ to indicate that, when adding those $\bm{\mathcal{F}}_2$ features, there are errors or approximations introduced 
due to the nature of fuzzy instead of exact join. In particular, $\bm{A}_{22}$  and $\bm{B}_{22}$ denote the 
covariance matrix under `perfect' match and that caused by errors, respectively. 
Our main result can be stated as the following theorem.
\begin{theorem}
\label{thm:largerSeparation} Suppose the data is generated according to \eqref{eq:gm}. Assume 
$\bm{u}_2^T \bm{A}_{22}^{-1} \bm{u}_2>c>0$, $||\bm{A}_{12}||_{F}=o(1)$, $||\bm{u}||_F \leq C$ for some
positive constants $c$ and $C$, and that the eigenvalues of both $\bm{A}_{11}$
and $\bm{A}_{22}$ are bounded away from $0$ and $\infty$. Then
\begin{equation}
\label{eq:largerSeparation}
\bm{u}_{\bm{\mathcal{F}}}^T\bm{\Sigma}^{-1}\bm{u}_{\bm{\mathcal{F}}}
= \bm{u}_1^T \bm{A}_{11}^{-1} \bm{u}_1 + \bm{u}_2^T \bm{A}_{22}^{-1} \bm{u}_2 - \bm{u}_2^T \bm{B}_{22}^{-1} \bm{u}_2 +o(1).
\end{equation}
\end{theorem}
\noindent
\textbf{Remarks}. 1) If the errors introduced by fuzzy join, i.e., inaccuracy in finding the ``best" instances to join 
and in averaging the matched instances, are small, then $\bm{u}_2^T \bm{A}_{22}^{-1} \bm{u}_2 > \bm{u}_2^T \bm{B}_{22}^{-1} \bm{u}_2$. 
That is, more benefits in having additional features than errors introduced. Under such cases, fuzzy join would be beneficial.\\[6pt]
2) Intuitively, if the set of shared features are very informative, then the ``quality" of 
fuzzy join will be high and errors introduced would be small. In such a case, the benefit of additional features outweigh 
errors due to fuzzy join, i.e., $\bm{u}_2^T \bm{A}_{22}^{-1} \bm{u}_2 > \bm{u}_2^T \bm{B}_{22}^{-1} \bm{u}_2$, 
we would expect that those $\bm{\mathcal{F}}_2$
features be helpful in improving the resulting classification accuracy. As to how much that helps, it also depends on how 
informative the set of original set of $\bm{\mathcal{F}}_1$ features are. If that is already ``good" enough then the resulting improvement 
via adding $\bm{\mathcal{F}}_2$ will be small due to the saturation effect.
\begin{proof}
The proof uses perturbation analysis \cite{HuangYanNIPS2008, TACOMA}, and follows 
a similar line of arguments as \cite{TACOMA}.
\\
\\
To simplify notations, write \[\bm{A} = \left[
\begin{array}{cc}
\bm{A}_{11}              & \bm{0}\\
\bm{0}            & \bm{A}_{22} + \bm{B}_{22}\\
\end{array}
\right]\] and \[\bm{E} = \left[
\begin{array}{cc}
\bm{0}              & \bm{E}_{12}\\
\bm{E}_{12}^T             & \bm{0}\\
\end{array}
\right]\] where $\bm{0}$'s denote null matrices with appropriate
dimensions and $\bm{E}_{12}=\bm{A}_{12}$. Thus $\bm{\Sigma} =\bm{A}+\bm{E}$. To facilitate
the calculation of
$\bm{u}_{\bm{\mathcal{F}}}^T\bm{\Sigma}^{-1}\bm{u}_{\bm{\mathcal{F}}}$, we will
first derive a Taylor's series expansion result. Since
\begin{equation}
||\bm{E}||_F^2=2||\bm{E}_{12}||_F^2=2||\bm{A}_{12}||_F^2
\end{equation}
and $||\bm{A}^{-1}\bm{E}||_F \leq ||\bm{A}^{-1}||_F \cdot ||\bm{E}||_F \leq
\sqrt{\mbox{rank}(\bm{A}^{-1})}||\bm{A}^{-1}||_2 \cdot ||\bm{E}||_F$ (by the sub-multiplicative property of the Frobenius 
norm \cite{GolubVanLoan1989} and the boundedness of the eigenvalues of $\bm{A}^{-1}$), 
the following Taylor's series expansion is valid
\begin{equation}
(\bm{I}+\bm{A}^{-1}\bm{E})^{-1}=\bm{I} - \bm{A}^{-1}\bm{E} +O[(\bm{A}^{-1}\bm{E})^2],
\end{equation}
where $O$ in the above is the big-O notation. It follows that
\begin{eqnarray}
\bm{u}_{\bm{\mathcal{F}}}^T \bm{\Sigma}^{-1} \bm{u}_{\bm{\mathcal{F}}} &=&
[\bm{u}_1, \bm{u}_2]^T (\bm{A}+\bm{E})^{-1}
[\bm{u}_1, \bm{u}_2] \nonumber\\
&=& [\bm{u}_1, \bm{u}_2]^T (I - \bm{A}^{-1}\bm{E} +O[(\bm{A}^{-1}\bm{E})^2])\bm{A}^{-1} [\bm{u}_1,
\bm{u}_2] \nonumber\\
&=& [\bm{u}_1, \bm{u}_2]^T (\bm{A}^{-1}-\bm{A}^{-1}\bm{E}\bm{A}^{-1} + O[(\bm{A}^{-1}\bm{E})^2] \bm{A}^{-1}) [\bm{u}_1,
\bm{u}_2] \nonumber\\
&=& [\bm{u}_1, \bm{u}_2]^T \bm{A}^{-1} [\bm{u}_1, \bm{u}_2] - [\bm{u}_1,
\bm{u}_2]^T \bm{A}^{-1}\bm{E}\bm{A}^{-1} [\bm{u}_1, \bm{u}_2] \nonumber\\
&& +[\bm{u}_1, \bm{u}_2]^T
O[(\bm{A}^{-1}\bm{E})^2] \bm{A}^{-1} [\bm{u}_1,
\bm{u}_2] \nonumber\\
&=& \mathcal{S}_1 + \mathcal{S}_2 + \mathcal{S}_3.
\end{eqnarray}
$\mathcal{S}_1$ can be calculated as
\begin{eqnarray}
\mathcal{S}_1&=& [\bm{u}_1, \bm{u}_2]^T\left[
\begin{array}{cc}
\bm{A}_{11}              & \bm{0}\\
\bm{0}            & \bm{A}_{22} + \bm{B}_{22}\\
\end{array}
\right]^{-1}[\bm{u}_1, \bm{u}_2] \nonumber\\
&=& \bm{u}_1^T \bm{A}_{11}^{-1} \bm{u}_1 +
\bm{u}_2^T (\bm{A}_{22} + \bm{B}_{22})^{-1} \bm{u}_2 \nonumber\\
&=& \bm{u}_1^T \bm{A}_{11}^{-1} \bm{u}_1 +
\bm{u}_2^T \bm{A}_{22}^{-1} \bm{u}_2 - \bm{u}_2^T \bm{B}_{22}^{-1} \bm{u}_2 + o(1),
\label{eq:quadEq}
\end{eqnarray}
assuming that $ ||\bm{A_{22}}^{-1}||_F^2 \cdot ||\bm{B_{22}}||_F = o(1)$.
We have
\begin{equation}
\label{eq:normIneq1} ||\mathcal{S}_2 ||_F \leq
||\bm{u}||_F^2 \cdot ||\bm{A}^{-1}||_F^2 \cdot ||\bm{E}||_F \leq C^2 ||\bm{A}^{-1}||_F^2 \cdot ||\bm{E}||_F =o(1)
\end{equation}
since $||\bm{A}||_F \leq \sqrt{\mbox{rank}(\bm{A})} ||\bm{A}||_2$ and $||\bm{A}^{-1}||_F \leq
\sqrt{\mbox{rank}(\bm{A}^{-1})} ||\bm{A}^{-1}||_2$ (where $||.||_2$ denote the 2-norm
of a matrix) and by the boundedness of the eigenvalues of $\bm{A}$ and
$\bm{A}^{-1}$. Similarly, we have
\begin{equation}
\label{eq:normIneq2} ||\mathcal{S}_3 ||_F \leq
||\bm{u}||_F^2 \cdot  ||\bm{A}^{-1}||_F^3 \cdot ||\bm{E}||_F^2 =o(1).
\end{equation}
Combining equations \eqref{eq:quadEq}, \eqref{eq:normIneq1} and
\eqref{eq:normIneq2} yields
\begin{equation}
\bm{u}_{\bm{\mathcal{F}}}^T \bm{\Sigma}^{-1} \bm{u}_{\bm{\mathcal{F}}} = \bm{u}_1^T
\bm{A}_{11}^{-1} \bm{u}_1 + \bm{u}_2^T \bm{A}_{22}^{-1} \bm{u}_2 - \bm{u}_2^T \bm{B}_{22}^{-1} \bm{u}_2 + o(1).
\end{equation}
The claim of the theorem is proved.
\end{proof}
\section{Conclusions}
\label{section:conclusions}
We have proposed a general approach to enhance learning from auxiliary data with shared features by fuzzy join. Fuzzy join 
allows the expansion of the target data by feature columns only available in the auxiliary data. Learning is enhanced with 
views or information from additional dimensions. Experiments on both synthesized and benchmark datasets show that fuzzy
join is effective. As fuzzy join finds `fuzzy' matches by {\it rpForests}, computation is very efficient with a log 
linear computational complexity. Also as we expand the feature columns by averaging the `top' matches, it is robust against
noises in the data. One additional contribution of our approach is the extension of the join concept in relational database 
to non-key based and allows non-exact matches, which greatly expands the utilities of the join operation.   
\\
\\
It is frequently observed that multiple datasets in the real world share feature columns. That is because those datasets might 
be about different aspects for similar population of entities. One example of entity is human, and many vendors are services 
providers (e.g., banking, credit cards, insurance, healthcare etc) with each focusing on one particular facet of human 
life due to specialization of industry sectors. As a result, we can potentially enhance the learning on such datasets by fuzzy join. 
This is especially relevant in privacy-sensitive computing environment where identification information of entities are often stripped. 
It is also relevant in applications that involve data from multiple vendors, such as those in e-commerce or medical applications 
where cross-data linkage is not feasible; fuzzy join provides a way to link data from different datasets in a data-driven fashion. 
\section{Acknowledgments}
Work by DY and HX is partially supported by the Office of Naval Research (ONR) Grant, MUST IV (N00014-23-1-2141), University of Massachusetts Dartmouth.

\end{document}